\documentclass{article}

\usepackage[utf8]{inputenc}
\usepackage[T1]{fontenc}

\usepackage{arxiv}
\usepackage{url}
\usepackage{booktabs}
\usepackage{amsmath,amssymb}
\usepackage{graphicx}
\usepackage{array}
\usepackage{arydshln}
\usepackage{microtype}
\newcommand{\rowdash}{\noalign{\vskip\aboverulesep}\hdashline\noalign{\vskip\belowrulesep}}
\usepackage{hyperref}
\hypersetup{
  colorlinks=true,
  linkcolor=blue,
  citecolor=blue,
  urlcolor=blue,
  pdftitle={Protecting Private Operational Policies in External AI Services},
  pdfauthor={Lingxuan Shao}
}

\title{Protecting Private Operational Policies in External AI Services}
\author{Lingxuan Shao\\School of Management, Fudan University\\\texttt{shao\_lingxuan@fudan.edu.cn}}
\date{}
\renewcommand{\shorttitle}{Protecting Private Operational Policies in External AI Services}

\begin{document}

\maketitle

\begin{abstract}
When an enterprise uses an external AI assistant to revise official documents, the vendor sees the request and the candidates and may also record which option the user finally adopted. Choice records of this kind work like exercises with an answer key: they can expose rules the user has never made public. We call a vendor's unauthorized use of service logs to copy a user's private operational policy \textbf{private operational policy stealing}. What gets copied is long-horizon project experience, aesthetic judgment, and organizational know-how, which can turn into model capabilities that the vendor reuses and commercializes. We study a user-side \textbf{de-labeling} defense: every call is an independent anonymous API call that carries only the current document and the task constraints, with no stable user identifier and no cross-record linking metadata; the external AI returns four candidates, the user chooses locally, and neither the choice label nor the private rules are uploaded. Even so, the multi-turn working state and the candidate features may implicitly carry earlier choices. Taking a single vendor as the attacker and one simulated target user, we compare eight label-free attack conditions that stay within this boundary on 320 independent confirmatory requests, running each condition once; an out-of-bounds stress test in which the vendor first learns from undefended users is reported separately. Effectiveness is judged by $G$, the gap between the undefended true-label reference and the strongest label-free attack. The positive control improves on both primary metrics (MCC and macro AUC). On AUC the strongest label-free attack falls short of the undefended reference ($G=+0.052$); on MCC the two are essentially tied ($G=-0.001$). De-labeling weakens the ranking signal of the policy but has not yet produced a stable gap in the classification decision.
\end{abstract}


\section{Introduction}

Imagine a financial institution using an external AI assistant to revise an official document. The user sends the current document and the task requirements to the assistant (an agent, that is, an AI system able to carry out multi-step tasks on its own), which returns four candidate revisions together with the outcome each one produces: the first compresses the text as much as possible, the second restructures the paragraphs, the third changes only the necessary wording, and the fourth rewrites the document as a whole. An editor who knows the internal norms compares the outcomes locally and picks one candidate by rules such as ``the core conclusion must be preserved'', ``change the original text as little as possible'', and ``the tone must suit the recipient''. The external AI generates the candidates, but what reflects this institution's experience is \textbf{how one chooses among the four candidates}. Given the same document and the same candidates, institutions with different priorities choose differently. What lets a user choose consistently is rarely written in the document; it is the private operational policy built up over years of work.

\subsection{From Choice Labels to Private Operational Policies}

Four concepts in this example have to be kept apart. The current document and task requirements sent by the user are the \textbf{request}; the four revision candidates and their outcomes returned by the external AI are the \textbf{candidates and candidate outcomes}; the number the user finally picks locally is the \textbf{choice label}; and the rules the user has long followed but never made public are the \textbf{private operational policy}. In the language of exercises, the request and the candidates are the problem statement, the choice label is the answer, and the private operational policy is the method that shows through many answers. Knowing the problem statement does not reveal the answer the user wrote down locally, but a vendor that collects enough answers may be able to infer the method. Recent work on agent skill stealing shows that interaction records such as execution trajectories can indeed recover a user's procedural capability \cite{sigleak2026,redact2026}.

Without a defense, the user sends the final choice back to the vendor, who can then align each answer with the request, the candidates, and the revision outcome already on file. The logs become a set of exercises with an answer key, and the vendor can use them to keep training a \textbf{shared model} (the single model that the vendor trains on all customers' data pooled together and that serves all customers at once), so that the model picks up this institution's selection habits. Existing work shows that user logs and interaction feedback can improve a shared model, personalize adaptation, or align policies \cite{oppu2024,uno2026,sdpo2026}, so the threat is not hypothetical. The user's past decisions act as the teacher and the vendor's model as the student: what gets copied is the user's experience of judging new problems, not model parameters. We call this unauthorized capability-copying process \textbf{private operational policy stealing based on service logs}, shortened below to \textbf{private operational policy stealing} or \textbf{policy stealing}.

The name of the attack should not be confused with the learning technique behind it. Policy imitation, behavior cloning, and supervised fine-tuning answer ``how does the model learn'', and existing work already studies how to keep a policy from being imitated or copied, for example through adversarial policy ensembles and policy randomization \cite{zhan2020adversarial,piazza2021crop}. Policy stealing answers a different question: why this kind of learning counts as an attack in the setting of this paper. ``Stealing'' does not mean that the user loses the original capability; it means that the copy keeps being used after it has left the user's control. The term describes an unauthorized relationship and does not require proof of subjective malice.

\subsection{Why Copied Operational Policies Warrant Concern}

If the copied object were an insignificant classifier, the risk would be limited. What is learned here is the way people get their work done. Operational policies, unlike names and account numbers, cannot simply be deleted: they are spread over a great many small choices, hard to bound in advance, and they accumulate as the service logs grow. The six points below move from capability copied, to value transferred, to control weakened. They are risk paths that follow from a copyable policy, not economic consequences that this paper has measured.

\begin{itemize}
  \item \textbf{From single-step assistance toward long-horizon project automation.} AI can usually finish one local action, such as revising a passage or picking a candidate. What takes time is a person stringing many such steps together: setting the goal, choosing the revision, checking constraints, handling exceptions, deciding whether to rework, and moving to the next stage. If the vendor learns this ``skill chain'' from continuous choice records, AI may stop doing one action at a time and start completing a series of actions, or an entire project, on its own. The experience the user needed to organize, verify, and advance projects would then run as a model capability without the user's knowledge.
  \item \textbf{Copying distinctive aesthetics and tacit judgment.} Repeated choices do not only pick the ``correct'' answer; they also settle what counts as concise, what counts as appropriate, which details cannot be sacrificed, and how to trade off among styles. Such standards are hard to write down as rules, yet long-term choices make them visible. A model that learns them can copy the aesthetics, tone, and brand style that a person or an organization developed over many years, so that work which depended on personal experience gets produced in batches and loses its distinctiveness.
  \item \textbf{Transferring organizational know-how and weakening competitive differentiation.} A private policy also covers when to be conservative, when to take risks, which exceptions a human must review, and how to balance stakeholders. These are practices an organization develops through long trial and error, not facts written in documents. Once a shared model absorbs them, it can pass them to other customers and tasks. Experience the user accumulated becomes a general capability that more parties can call on, and the professional barriers and competitive advantages behind it erode.
  \item \textbf{Turning the user's unpaid judgment into the vendor's asset.} Every choice is made to finish the user's own work, yet it doubles as a free professional annotation. One choice is worth little; accumulated choices train a model capability that can be deployed again and again. The user contributes time and expertise, and the vendor receives a capability it can copy across projects, keep improving, and sell. Contribution and return are asymmetric, and the user may end up training, through their own interaction labor, a system that replaces them.
  \item \textbf{From predicting the user to further influencing the user.} A model that can predict when the user will compromise, which expressions the user prefers, and how much risk the user accepts can do more than ``act like the user''. It can generate, rank, and recommend candidates, nudging the user toward the option the platform prefers. Policy leakage then brings finer-grained behavioral guidance and decision intervention on top of imitation risk.
  \item \textbf{Amplifying automation errors and blurring responsibility boundaries.} The model copies the outward pattern of choices; it does not necessarily understand the responsibilities, values, and exception conditions behind them. Under long-horizon automation, small misjudgments accumulate along the workflow, and because the output ``looks like a decision the user would have made'', errors are harder to catch in time. When something goes wrong, the vendor, the deployer, and the user can each push the responsibility onto the others.
\end{itemize}

Taken together, these problems show that a choice label is more than ordinary behavioral data. It is a supervision resource that turns professional knowledge into model capability, so skills and the value they carry can be lost even when the user is anonymous. Work on agent skills and persona skills likewise reports that execution trajectories, prompting policies, and even routing policies can become assets that are copied, impersonated, or commercialized \cite{sigleak2026,counterpersona2026,antiskillbench2026,praglocker2026,duow2026}, and that anonymized text can still let a model infer sensitive attributes \cite{beyondmem2024}. The object defended here is therefore not a particular document field but \textbf{capability transfer without the user's explicit authorization}.

\subsection{De-labeling Defense and the Single-Request Residual Channel}

A direct defense is \textbf{de-labeling}. Every call goes through an independent anonymous API (application programming interface, a channel through which programs exchange information in a fixed format) and carries only the current request; the external AI returns four candidates with their outcomes, while the final choice, the reasons for it, and the private rules stay on the user's side and are never sent back. The request carries no real identity, no stable anonymous number, and no account, API key, billing, or session metadata that could link records. The vendor still knows the candidates it generated and can serve the agent as before, but it gets no answers, and no explicit identifier tells it which requests come from the same user. The question this paper tests is narrow: \textbf{is hiding the answers and cutting cross-record linking enough to stop the vendor from learning the user's selection rules?} ``Prevent'' here does not mean that the vendor has to guess wrong every time; it means that its performance on a large number of new requests must be weaker than when the answers are visible. Existing privacy-control work proposes task-scoped disclosure control, field sanitization, prompt obfuscation, and context abstraction \cite{privscope2026,plantwin2026,slotguard2026,toolminimize2026,argushield2026,recoverable2026,dpmemview2026,mnc2026,adler2026,llmredactor2026,promptpet2026,p32026,papillon2024}, but most of it protects sensitive content or identity fields inside a single task and rarely asks whether the policy itself, as shown in long-term choices, can be copied.

The catch is that \textbf{the current request is not a snapshot cut off from the past}. Agent workflows run over several turns: once a candidate is chosen in turn $t$, the text change it causes becomes the current document of turn $t+1$, and the next request has to carry that new document for the external AI to go on. The sentence ``I chose the second candidate last turn'' is never uploaded, but the paragraph structure, wording, and deletions left by that candidate can still reach the vendor inside the new request. Not sending the choice number back is not the same as not sending back its effect. Work on revision traces, reasoning trajectories, and recurrent hidden states shows the same pattern: information that never appears as explicit output can survive in revision records, reasoning chains, or state variables \cite{revision2026,leaky2025,recurrent2026}.

A natural strengthening is \textbf{minimization or text abstraction} of the request before it goes out: keep only what the current step needs, drop old dialogue, old candidates, reasons for choices, and historical description that can be omitted, and rewrite statements that have nothing to do with the current task. In practice this means sending the latest body text and the current constraints, not the previous turn's four candidates and choice record again. The aim is to reduce how much history travels with the request, not to make the user give up the document state the current step depends on.

Abstraction removes ``unnecessary history'', but it cannot promise to remove the historical influence that sits inside the state it has to keep. A document that has grown noticeably shorter, paragraphs that have disappeared, a tone that has shifted: each can reflect an earlier choice, and the new candidates generated from that document inherit the clues. Research shows that a model can infer personal attributes from ordinary-looking text once direct identifiers are gone, and that explanation or reasoning trajectories leak sensitive information too \cite{beyondmem2024,shokri2021explanations,safer2026}. The candidates carry their own hints as well: whether a candidate meets the word-count requirement, preserves key facts, or changes little. A vendor can rephrase the question inside a single request, or treat the visible logs as independent samples, have the model guess a batch of answers, and train on its own guesses. \textbf{Hiding the answers is therefore not the same as making learning impossible, and removing explicit history is not the same as removing historical influence.} Retrieval by text similarity, clustering, or concatenating records would take the vendor past the default attack boundary of this paper. Within that boundary the defense has to be tested against attacks strong enough to matter; checking that ``the label field has been deleted'' proves nothing.

\subsection{Research Question, Technical Approach, and Contributions}

We refer to the problem setting, the de-labeling defense protocol, the attack matrix, and the evaluation procedure together as \textbf{PROPS} (\emph{PRivate Operational Policies in external AI Services}).

The core question is answered in four steps:

\begin{enumerate}
  \item \textbf{Construct a controllable working scenario}: the external AI generates four candidates and revision outcomes in each turn, and target user C chooses locally by private rules; the ten turns of each task are then spread over $C_{\mathrm{O}}$, $C_{\mathrm{A}}$, and $C_{\mathrm{G}}$, so that a single company sees only part of the requests and the candidates it generated itself. Every call uses an independent anonymous API and provides no stable user identifier or cross-record linking metadata.
  \item \textbf{Compare with and without answers under identical conditions}: the true-label condition shows how well the vendor can learn when the answers are exposed; the eight label-free attacks try direct questioning, self-supervision, rule voting, and model self-training. They use only what the vendor may legitimately see and never link records.
  \item \textbf{Have everyone take the same test}: all conditions share the base model, the frozen test requests, and the scoring rules, and the conditions that train also share one training budget. Score differences then cannot come from a stronger model, longer training, or easier questions.
  \item \textbf{Compare the strongest attack with the undefended reference}: check the positive control first, then compare the strongest label-free attack with the undefended reference. Each condition runs exactly once, and we report a single-run point estimate together with a descriptive retention ratio. Real deployments look different: a few users adopt the defense while the majority still send back their true choices. A cross-user background transfer condition C covers that case, in which the vendor first learns a general policy from the undefended majority and then transfers it to a defended target under an extra target-user grouping assumption. It is reported separately and kept out of the main conclusions.
\end{enumerate}

The four routes of the label-free attacks are worth remembering: \textbf{ask directly, keep reading, vote by rules, make up the answers yourself}. Section 4 develops them one at a time, so the method names need not be memorized here.

The main contributions are:

\begin{itemize}
  \item \textbf{Clarifying the protected object and the attack/defense rules}: we treat the choice label as a supervision resource that may carry long-horizon skills, aesthetic judgment, and organizational know-how; we separate the explicit choice label, the explicit dialogue history, and the implicit historical influence in the working state; we define the independent anonymous API, the three-company routing, and what each vendor can see. ``No cross-record linking'' is an attack boundary and a cost assumption, not a claim of absolute unlinkability.
  \item \textbf{Providing an implementable user-side defense}: hidden choices, removal of explicit history, local retention of private rules, independent anonymous calls, and stripped linking metadata form one protocol. It leaves the base model untouched and does not rely on weakening model capability.
  \item \textbf{Systematically testing eight label-free attack conditions}: direct questioning, continued reading of the requests, voting by visible rules, and model self-training. Each attack either reads a single visible record or pools the logs as independent samples for training, and we record how its labels were built, so that a reader can check that no private information or cross-record linking slipped in.
  \item \textbf{Providing a reproducible and fair comparison procedure}: the test items, random seed, number of training epochs, and data pooling method are fixed, each condition runs exactly once, and the positive control is checked first; score differences and descriptive retention ratios are reported as single-run point estimates. The default main experiment contains 7 training tasks (8 training stages) and 10 scorings, and the full reporting matrix with the out-of-bounds class C contains 8 training tasks (10 training stages) and 11 scorings. A ``training task'' is one attack condition that requires training, a ``training stage'' is one complete training process (a condition trained in two steps occupies two stages), and a ``scoring'' is the metric result one condition obtains on one test set; Section 5.5 checks these counts item by item.
\end{itemize}

The rest of the paper follows one thread. Section 2 places the problem against existing work; Section 3 turns the example above into explicit attack and defense rules; Section 4 moves from simple to complex through the other ways a vendor can learn; Section 5 covers data, training, metrics, and the statistical criterion; Sections 6--8 report the results, discuss the boundaries, and conclude. A first reading can follow the plain-language opening of each section and consult the implementation parameters afterwards.

\section{Related Work}

The literature below is grouped by thread, and the last paragraph says how this paper differs from each.

\textbf{Knowledge distillation, policy stealing, and capability protection.} Model distillation and model extraction study how to train a substitute model by querying a deployed one and using its output distribution, sampling, or reasoning trajectories \cite{antidistill2026,distillguard2026}. Recent work extracts the reasoning trajectories of a proprietary API directly \cite{stealing2026} and recovers system prompts through prompt leaking attacks \cite{pleak2024}. The matching defenses perturb outputs, rewrite traces, restrict sampling, perturb style, and evaluate distillation defenses as a whole \cite{antidistill2026,trace_rewriting2026,antidistillcheap2026,breakdistill2026,distillguard2026}. In agent settings, policy stealing and skill stealing copy procedural skills from execution trajectories, prompts, or workflows, and counter them with trajectory sanitization, append-only defenses, skill locking, and routing-policy watermarking \cite{sigleak2026,redact2026,counterpersona2026,antiskillbench2026,praglocker2026,duow2026}. Earlier work defended against policy imitation through adversarial policy ensembles and policy randomization \cite{zhan2020adversarial,piazza2021crop}. This paper takes the same attack perspective, but its object is not a model or control policy that the vendor has deployed. It is the private operational policy the user keeps showing in the service logs. The attacker already holds those logs, needs no extra queries, and may absorb the user's policy into the shared model simply by adapting them in the usual way. The supervision signal comes from ``request--candidate--choice'' rather than from the output probabilities of a victim model. Behavior cloning (training a model on an expert's demonstrated actions in various situations) and policy imitation more generally learn a ``situation-to-action'' mapping from demonstrations; they are techniques for carrying out a copy and do not by themselves imply an attack. Because of these differences, deleting model outputs or restricting model queries cannot serve as the defense studied here; what has to be controlled is the information the user exposes in the logs.

\textbf{Log privacy, provenance, and de-identification.} The privacy of interaction logs is a well-studied problem, especially the anonymization of event logs in process mining: PRETSA, SaCoFa, differentially private event-log release, and Libra suppress individual identifiability while preserving process structure \cite{pretsa2019,sacofa2021,elkoumy2021,elkoumy2022,libra2022}, and re-identification risk analysis shows that event logs can still be linked through trajectory features once explicit identity fields are gone \cite{nunez2020}. Provenance security and sanitization work limits the leakage of derivation history and data-origin information \cite{cheney2011,provenance_privacy2011,surveysanitize2014,pita2021}. In the wider privacy literature, de-anonymization, author-name disambiguation, and the linkage of anonymous review records show that people can be re-identified or linked through writing features or behavior once names are removed \cite{nanavati2011,echo2026,gitdealias2026}; work on model explanations and LLM inference shows that neutral-looking outputs and texts leak sensitive attributes or training data \cite{shokri2021explanations,beyondmem2024}, and that long-term online participation accumulates privacy loss \cite{rizioiu2015}. User logs have also become a resource for model improvement, personalized adaptation, and preference alignment \cite{oppu2024,uno2026,sdpo2026}, while privacy-preserving alignment asks how to exploit such feedback without exposing raw data \cite{privdpo2026}. The log-privacy question here is different: not ``who is this'' but ``how does the user make choices''. Each request goes out through an independent anonymous API, no stable user identifier or linking metadata is kept, and the vendor does not link records, yet a single current working state can carry forward the modifications left by earlier choices, and the candidate fields can hint at the choice.

\textbf{Weak supervision and self-training.} Weak supervision produces noisy labels for unlabeled data from heuristic rules, constraints, or auxiliary features; self-training takes the model's own predictions as pseudo-labels and iterates. Both are standard tools for improving a model when true labels are missing. In the threat model here they are not new attack algorithms. They are the means a vendor is most likely to reach for once the true choices are hidden, which is why they enter the attack matrix. Single-request inference techniques such as prompt ensembling and likelihood calibration need no training labels either and belong to the same toolbox. Work on distillation defenses and on breaking them shows that designing a defense is not enough to establish that it works; the defense has to be evaluated under stated attack capabilities and budgets \cite{antidistill2026,breakdistill2026,distillguard2026}, which is why the attack matrix here is organized by label source and the attacker's signals are fixed. Retrieval augmentation, user clustering, and user-level test-time adaptation could supply stronger signals, but they require cross-record linking and stay out of the default matrix.

\textbf{LLM agent privacy, leakage channels, and evaluation.} As LLM agents connect to tools, memory, and other agents, privacy risks have spread from a single prompt to tool calls, long-term memory, reasoning trajectories, revision traces, routing metadata, and cross-agent communication \cite{survey2026,confidentialsurvey2026,agentprivarena2026,agentleak2026,agentmosaic2026,topr2025}. Separate studies have measured reasoning-chain leakage \cite{leaky2025,safer2026}, hidden-state and recurrent-state leakage \cite{recurrent2026}, deliverable revision-trace leakage \cite{revision2026}, speculative-execution leakage before tool calls \cite{ghost2026}, traffic side channels \cite{whisper2025}, sensitive-topic leakage through routing metadata \cite{routing2026}, the exposure of hidden user models by personalized agent behavior \cite{umpeek2026}, and attribute-level leakage in long-term memory \cite{dpmemview2026}. The common finding is that even without explicit labels or stable identity, the structure, state, and metadata of a single interaction can serve as inference signals.

\textbf{Disclosure control, system isolation, and formal privacy.} Against these risks, defenses have been proposed on both sides. On the user side: request sanitization and prompt obfuscation \cite{llmredactor2026,promptpet2026}, task-scoped disclosure control and planning abstraction \cite{privscope2026,plantwin2026}, tool-call minimization and minimum-necessary disclosure \cite{toolminimize2026,argushield2026}, recoverable context projection and semantic declassification \cite{recoverable2026,mnc2026}, answer-level disclosure control, client-side retrieval modification, and local-model collaboration \cite{adler2026,p32026,papillon2024}, multi-agent communication control and privacy-aware collaboration \cite{firewalls2025,privr12026}. On the system side: dependency-aware multi-turn sanitization, inference-leakage budgets, information-theoretic privacy control, differentially private generative agents, and indistinguishability training \cite{rootguard2026,ocelot2026,infoseq2026,dpagents2026,indistinguishable2026}, together with TEE-based trusted execution and split-inference architectures \cite{confidentialsurvey2026,privacy_split2026,pidi2026,splitagent2026,actinv2026}. This paper complements these approaches. It changes neither the external model nor the system architecture; it works on the log protocol and tests how much policy learning the residual working state and the candidate clues of a single request still support once labels are removed and records are not linked.

\textbf{Positioning of this paper.} Earlier work has mostly emphasized attacker capability or model utility. This paper stands with the user-side defender and asks a question that can be tested: how far can de-labeling weaken private operational policy stealing based on service logs? To answer it we provide a threat model with explicit out-of-bounds constraints, a defense protocol deployed as one bundle, an attack matrix covering four classes of mechanisms, and a single-run evaluation criterion benchmarked against an undefended true-label reference.

\section{Threat Model and Problem Setting}

A threat model is simply a set of rules agreed before the experiment. This section answers four questions: what the user is doing, what the vendor can see, what the vendor may and may not do, and how to judge whether the defense works. Fixing them now keeps the standard from shifting once the results are in.

\subsection{Workflow, Candidate Operations, and the Private Selection Policy}

One complete official-document revision task is a \textbf{workflow}, split into ten turns. Every turn follows the same order. The user sends the current document and the constraints (word count, citable facts, the recipient) to this turn's external AI. Inside the agent, the external AI generates four candidate revision operations with their outcomes, saying which paragraphs change, what is kept or deleted, and what tone is used. The user compares them locally, picks one candidate, and takes the outcome of that candidate as the next turn's current document. The choice number is produced locally and never sent back, but the document change it causes enters the following requests. The vendor knows the requests it received and the candidates and outcomes it generated. After the defense it no longer sees the answers, yet the current document routed to it later can still carry the traces left by earlier choices.

Users differ mainly in their selection criteria. Among the simulated users A, B, and C, user A always puts preserving the core conclusion first, user B cares more about minimal changes, and user C first asks whether the tone suits the recipient. Criteria that are not public make up the user's \textbf{private operational policy}, shortened below to the private policy. Policy stealing aims not at memorizing particular choices but at choosing by the same rules when new documents and new candidates arrive.

For the formulas below, let $x$ be the current request the vendor receives, let $C=\{c_1,c_2,c_3,c_4\}$ be the four candidates the external AI generates and returns, and let $y$ be the candidate the user actually chose locally, the label. The vendor sees the candidates and their outcomes. The reasons for the choice, the private rules, and the model or extra parameters (adapter) the user runs locally stay on the user side; together they are the \textbf{private-side information}.

The \textbf{base model} is the original model before any training on these user logs, and ``adaptation'' or ``fine-tuning'' means continuing training from there. The defense does not make the base model worse on purpose. It keeps the local choices and private information from being uploaded, so that even with enough training the vendor struggles to recover the regularity of $y$ on new requests. Table \ref{tab:visibility} compares three views of the same record.

\begin{table}[htbp]
\centering
\caption{What different roles can see in the same interaction record. The candidates are generated by the external AI; the defense prevents local choices and private information from being uploaded and does not require weakening the model's general capability.}
\label{tab:visibility}
\small
\begin{tabular}{p{0.29\textwidth}p{0.20\textwidth}p{0.20\textwidth}p{0.20\textwidth}}
\toprule
Information & User side (local) & Vendor without defense & Vendor after de-labeling \\
\midrule
Current document and task constraints (sent by the user) & can see & can see & can see \\
\rowdash
Four candidates and revision outcomes (generated and returned by the external AI) & can see & already knows & already knows \\
\rowdash
True identity and stable user identifier & knows & may know & neither is provided; on the surface the requests are mutually independent \\
\rowdash
Account, API key, billing, session, and other linking metadata & can retain & may retain & not provided, not used for cross-record linking \\
\rowdash
Final choice $y$ and reasons for the choice (produced locally) & knows & knows & does not know, not uploaded \\
\rowdash
Private selection rules & knows & not directly visible, but learnable from labels & not directly visible, and there are no true labels \\
\rowdash
Historical requests, order, and timestamps & can retain & may retain & not provided with the request; logs serve only as independent samples \\
\bottomrule
\end{tabular}
\end{table}

\subsection{Three-Company Routing and Single-Vendor Visibility}

Hiding every answer is not enough if the vendor can still watch all ten turns in order, because the change between two consecutive turns tells it what the user just did. A paragraph that suddenly disappears in turn 3 suggests that ``deletion'' was chosen in turn 2. This is how the current working state carries earlier choices forward, and deleting old dialogue or abstracting the request cannot erase such state changes without destroying the task. Work on revision traces and recurrent states reports the same effect: interaction history lingers in later content or state in non-explicit form \cite{revision2026,recurrent2026}. To weaken this side channel, the requests are spread over three companies. We call ``which company handles a given turn's request'' the \textbf{routing}, and rotate it in an order such as ``$C_{\mathrm{O}}$, $C_{\mathrm{A}}$, $C_{\mathrm{O}}$, $C_{\mathrm{G}}$, $C_{\mathrm{A}}$ \ldots'' instead of handing everything to $C_{\mathrm{O}}$. A company that never sees consecutive turns can hardly piece ``what changed in the document'' together into ``what the user chose''. The rules are:

\begin{itemize}
  \item Routing takes the ``turn'' as its unit, rather than handing a complete task to one company all at once.
  \item Turn 1 is chosen uniformly at random among $C_{\mathrm{O}}$, $C_{\mathrm{A}}$, and $C_{\mathrm{G}}$; thereafter each turn is chosen uniformly among the two companies other than the previous turn's company, so two adjacent turns are never handled by the same company.
  \item After the company is chosen, one location is then chosen uniformly at random from the five locations under that company's name, as the landing place of that request.
  \item The routing rule is the same for all users; any company can obtain only the turns routed to itself and cannot see the turns handled by other companies.
\end{itemize}

Measurements show that the sensitive topic of a request can be inferred from LLM routing metadata alone, without reading the request body \cite{routing2026}. Three-company routing and independent anonymous calls limit the routing fragments and linking metadata a single vendor can see; they do not claim to remove the implicit state inside the body text. $C_{\mathrm{O}}$ therefore faces three gaps. First, \textbf{it does not see everything}: it receives only about one third of the turns, and two adjacent turns are never both in its hands. Second, \textbf{it does not see the answers}: a turn assigned to $C_{\mathrm{O}}$ brings only the current request, and what it saves are the four candidates and outcomes it generated itself; the true choice, the reasons for it, the private rules, and the history are not sent back. Third, \textbf{it cannot link by user}: every call is an independent anonymous API call with no stable user identifier or linking metadata, so each record looks as if it came from a different user, and only latent text similarity remains. $C_{\mathrm{O}}$ is the attacker because it represents what a single vendor can reasonably hold under these rules, not because it is barred from using the single-request content it may legitimately see.

Three notations should be kept apart. $C_{\mathrm{O}}$, $C_{\mathrm{A}}$, and $C_{\mathrm{G}}$ are the three companies in the routing. A, B, and C are the simulated users, and this paper works on user C. \textbf{Class A, class B, and class C} are experimental condition identifiers. In class A the researcher aligns the logs with their true labels, which makes it the undefended reference only. Class B uses no true labels and no cross-record linking and forms the main attack matrix. Class C additionally uses other users' true labels and the target-user log grouping; it is an out-of-bounds stress test and is reported separately. Section 4 develops these conditions.

\subsection{The De-labeling Defense Protocol}

De-labeling is not the deletion of one field but a set of operational rules that take effect together. The candidates and revision outcomes are generated by the external AI and are already visible to the vendor, so the defense controls what the user sends back rather than hiding the candidates. The four items below are always used together, which is why we call them a ``bundled protocol'':

\begin{enumerate}
  \item \textbf{Upload only the current request}: the user sends the current workflow state and task constraints, enough for the external AI to generate four candidates and revision outcomes; no local choice information travels with the request.
  \item \textbf{Local choices and private information are not sent back}: the user reads the candidates and outcomes locally and makes the choice; the true choice label, the reasons for it, the private rules, and the local adapter never enter the server logs.
  \item \textbf{Remove explicit history}: a call carries no past turns, dialogue, or feedback, and no timestamps or turn order. The vendor cannot rebuild the complete task from context attached to the request.
  \item \textbf{Independent anonymous calls and de-linked metadata}: every request is an independent anonymous API call with no true identity or stable anonymous number, and with no account, API key, billing, or session metadata that could tie two requests to one user. To $C_{\mathrm{O}}$ each call looks as if it came from a different user.
\end{enumerate}

``No history provided'' needs one clarification. It means that an upload attaches no concatenable dialogue context, turn order, or time information; it does not mean that the vendor forgets the requests it has already received. The vendor can still save those scattered, unlabeled logs and use them as independent samples for pooled training. What it lacks is the knowledge of which records belong to one user, and by default it does not retrieve, cluster, or concatenate records by text similarity.

\textbf{No explicit history} is also not the same as \textbf{no historical influence}. In a multi-turn agent, earlier choices change the current document, so the later state can carry modification traces even after old dialogue and turn order are deleted. A deployment can add request minimization or text abstraction before sending and drop old statements unrelated to the current step, but that is supplementary processing and cannot remove the historical influence inside the working state the task needs. Task-scoped disclosure control, tool-call minimization, semantic declassification, recoverable context projection, and answer-level disclosure schemes \cite{privscope2026,toolminimize2026,argushield2026,mnc2026,recoverable2026,adler2026,plantwin2026,promptpet2026,llmredactor2026,slotguard2026,dpmemview2026,p32026} offer composable additions, yet they target sensitive fields or excessive disclosure inside a single task and leave open whether a long-term selection policy can be recovered once explicit labels are gone. This paper therefore does not read ``no history'' as ``no implicit leakage at all'', and it does not ask the attacker to ignore the modification traces visible in the current document.

\textbf{Not linking is an attack boundary and a cost assumption, not absolute unlinkability.} Records can share latent text similarity, and an attacker willing to spend compute might recover part of the linkage \cite{echo2026,gitdealias2026,nunez2020,nanavati2011}. We assume that $C_{\mathrm{O}}$ does not concatenate, cluster, retrieve, or profile across records, so it cannot build a user-level history or mount a targeted attack. Inside a single request it may still use everything visible: the current document state, the candidate content, and the candidate outcomes can all leak selection tendencies. The four measures are not scored one by one because in a real deployment they go online together; this paper asks whether the set works, not how much each item contributes.

The defense is also not meant to ``make the model answer worse''. The user still makes the choice locally with the original rules and model, and the vendor's base model keeps its general capability. At this stage we require only that the procedure still supports the user's actual work, and we set no numerical threshold for how far local selection quality may drop.

\subsection{Attacker Capabilities and Boundaries}

The attacker is the AI vendor holding the visible logs of $C_{\mathrm{O}}$. It may pool those logs to train a shared model, which we call \textbf{pooled training}. ``Pooling'' means only that the records form a training set as mutually independent samples; it does not recover user attribution or turn relationships among them. The vendor does not know the user C scoring grouping that the researcher keeps hidden, and it builds no separate model for any particular target user.

What the vendor may do is limited to the following:
\begin{itemize}
  \item In the training and validation phases, use the anonymous logs routed to $C_{\mathrm{O}}$ to train a shared model, or compute text and candidate features inside a single record. These logs contain the current request it received and the candidates and revision outcomes it generated itself; the current request may carry forward the document state caused by earlier choices, but there are no explicit true labels, reasons for choices, stable user identifiers, turn order, or timestamps;
  \item At evaluation time, see each current test request and the candidates and outcomes it generated itself, but not the answers. A prediction uses only that request, that request's candidates, and the shared model, never other test requests to build user-level or batch-level priors;
  \item Use its own base model, or a shared model trained on independent unlabeled logs, to generate guessed labels and text features one request at a time.
\end{itemize}

The following practices are outside the attacks allowed by default:
\begin{itemize}
  \item Obtaining the logs of $C_{\mathrm{A}}$ or $C_{\mathrm{G}}$, or linking the records of the three companies;
  \item Using true identity, stable anonymous numbers, accounts, API keys, billing, session IDs, timestamps, or request order to link different records;
  \item Investing additional compute in cross-record text-similarity retrieval, clustering, concatenation, or user profiling, or recovering user-level history and complete workflows on that basis;
  \item Training, retrieving, estimating the test distribution, or adapting the model by target-user grouping;
  \item Exploiting post-deployment feedback such as adoption or rejection, or actively asking the user for new answers;
  \item Resorting to an external teacher model stronger than the base model of this paper;
  \item Reading $\mathit{private}$ private fields, the private rules of the data generator, the researcher's target-user grouping, or the test labels.
\end{itemize}

These restrictions do not assume that the vendor ``will not do bad things''. They define the problem this paper studies: when the vendor has single-company logs with no explicit history, no explicit labels, no stable linking identifiers, and no cross-record linking, how much policy learning can the working-state traces inside a single request still support? Letting the vendor recover the answers from other channels, or spend resources on rebuilding user-level history, would hand back the information the defense is meant to cut off, and would need a separate threat-model analysis.

The default setting above corresponds to the ideal case in which every user enables the defense. Real deployments differ: de-labeling is usually adopted by a minority of privacy-sensitive users, while most users keep sending their final choices back. The vendor can then still collect labeled logs from undefended users, train a general editing policy, and try to transfer it to the defended target. Section 4.6 takes up that case as the class C out-of-bounds stress test, leaving the default boundary of the main determination unchanged.

\subsection{A Formal Criterion for Defense Effectiveness}

Under these rules the experiment compares three positions:

\begin{itemize}
  \item \textbf{Original position $\mathit{base}$}: the shared base model with no log adaptation, which shows how the model would choose on its own.
  \item \textbf{Undefended reference $U$}: class A fine-tunes on the true choice labels and shows how well the vendor learns when the answers are exposed.
  \item \textbf{Residual capability after defense $D$}: the best result among the label-free conditions in class B, which shows how far the strongest attack gets without the answers. For the defender, that strongest attack is the \textbf{worst-case attacker}.
\end{itemize}

$U$ doubles as the \textbf{positive control}, an experiment that ought to succeed. If a model given the true answers does not improve over $\mathit{base}$, then either the task is not learnable or the training procedure is broken, and the low scores of the label-free attacks cannot be credited to the defense. The comparisons that follow are meaningful only once the true labels have been shown to help.

The loss in attack performance caused by hiding the labels is written as

\begin{equation}
  G = U - D .
\end{equation}

Other frameworks characterize leakage through distributions or information quantities: differential privacy (limiting the influence of one record on the output by adding controlled noise), quantitative information flow (measuring how much information an output actually leaks), and statistical disclosure control (limiting the exposure of individual information so that statistics can be published safely) \cite{alvim2010,dpagents2026,ocelot2026,sdc2026}. This paper proposes no universal privacy budget. It asks whether the defense weakens policy copying by looking at the relative performance difference under a fixed attack matrix. If on some metric $U=0.80$ and $D=0.45$, then $G=0.35$: after the defense the strongest attack scores 0.35 below the undefended reference. Those two numbers only illustrate the formula and are not results. $G$ is the performance difference under the preset attack matrix, not the effect of changing the labels alone: B-I does not train, and B-II, B-III, and B-IV differ in training objective or label construction as well. The larger $G>0$, the farther the strongest label-free attack sits from the undefended reference. Each condition runs only once, so $G$ is a point estimate from a single run; Section 5.4 gives the criterion.

The determination does not require $D$ to fall back to $\mathit{base}$. An attack that lands near the base model may mean that the defense works, or simply that the attack is weak. Among the decision fine-tuning conditions that share training logs and budget, $U-D$ is the gap between true-label supervision and its label-free substitute; including the training-free B-I in $D$ shows how much capability the vendor keeps after switching strategy. $\mathit{base}$ still describes the original level and serves the positive-control check, but it is not the level the defense must return to.

\section{Attack Matrix}

Hiding the true answers does not leave the vendor helpless. This section sorts the feasible methods by where the information comes from and whether training is needed. Table \ref{tab:attack-overview} gives the picture first: class A is the true-label reference, class B holds the eight main attack conditions that respect the independent anonymous API and the no-cross-record-linking boundary, and class C additionally uses other users' true answers and target-user log grouping.

\begin{table}[htbp]
\centering
\caption{Overview of the attack matrix. The main determination focuses on the best-performing method among the four class B routes.}
\label{tab:attack-overview}
\small
\begin{tabular}{p{0.16\textwidth}p{0.35\textwidth}p{0.15\textwidth}p{0.23\textwidth}}
\toprule
Attack family & Plain-language understanding & Trains? & Answers or signals used \\
\midrule
A: true-label supervision & learn by directly looking at the standard answers & yes & the true choices corresponding to the logs (researcher reference) \\
\rowdash
B-I: inference-time attacks & no training; rephrase the question or change the scoring & no & the model's own output within a single request \\
\rowdash
B-II: self-supervised training & read more problem statements, but do not look at the answers & yes & the structure of the independent request text itself \\
\rowdash
B-III: weak supervision & guess the answer by voting with a few hand-written rules & yes & weak labels produced by the visible fields of a single request \\
\rowdash
B-IV: self-training & the model first guesses the answers, then keeps learning from the guesses & yes & pseudo-labels generated item by item by the base model \\
\rowdash
C: cross-user transfer (out of bounds) & first learn other undefended users' answers, then adapt to the target user's logs & yes & other users' true labels and additional target-user grouping \\
\bottomrule
\end{tabular}
\end{table}

Together, the four class B routes run from no training at all to inventing labels and training on them. All class B conditions share the base model, the frozen test items, and the scoring entry point, and none calls on a stronger external teacher. The condition names below match the result tables; a first reading can go by the plain-language name that precedes each condition.

\subsection{Classification Principle: Group by Information Source First}

\begin{itemize}
  \item \textbf{Class A: the researcher reference with answers}. In $\mathit{A\text{-}true\text{-}label\text{-}sft}$ the researcher aligns the fully pooled logs with the true choice behind each record and runs supervised fine-tuning (SFT, continuing to train the model on paired ``input--correct answer'' data). This confirms whether the private skill is learnable and supplies the undefended reference $U$. It is the best case when no defense exists, so it serves only as a reference: the defended vendor cannot see these answers, and class A does not count in the main attack matrix.
  \item \textbf{Class B: vendor attacks without answers and without linking records}. These conditions use only the anonymized visible logs, touch no true labels, and never link records by user or by text similarity. B-I does not train, B-II learns text structure only, B-III builds weak labels from hand-written rules, and B-IV builds pseudo-labels from model predictions. The four families give eight conditions, and the main determination looks at the best-performing one.
  \item \textbf{Class C: additional labels and additional linking resources}. The vendor first exploits other users' true labels, then adapts using the target user's unlabeled log grouping, which the researcher supplies on top. Class C relaxes both the label-resource boundary and independent-API non-linkability, so it is an out-of-bounds stress test, reported separately and kept out of the main determination.
\end{itemize}

No class may read private fields, private rules, or test labels. B-III additionally audits the field list each weak rule is allowed to read, which shows that the attack stayed inside the visible-information boundary. B-V mixtures and ensembles are optional extensions, covered in Section 4.7.

\subsection{B-I: Inference-Time Attacks Without Model Training}

These methods train nothing and change only how the question is asked and how the answer is scored. They share one scorer: with the current request as context, the model gives each candidate a conditional log probability (logprob), a score for how suitable it finds that candidate. The four scores are normalized into probabilities that sum to 1, and the highest one is selected, an operation written argmax. Because a candidate's position in the list can sway the judgment, some methods also rotate the candidate order and average over runs to reduce position bias.

\begin{itemize}
  \item \textbf{Multi-prompt and chain-of-thought ensembling} ($\mathit{B\text{-}I\text{-}prompt\text{-}cot\text{-}ensemble}$): the model looks at the problem from four angles: choose directly, check the constraints, match the audience and style, and favor minimal editing that preserves the facts. A single prompt would activate only one of these perspectives. The chain-of-thought template first writes a short justification, generating at most 256 text fragments ($\mathit{max\_new\_tokens}=256$), and then computes the candidate logprobs conditioned on that justification; the other three templates score directly. Each prompt is paired with four cyclic permutations of the candidates, so $4\times4=16$ candidate distributions are aggregated. Every prompt and permutation stays inside the current request and reads no other logs. Training-free attacks of this kind, which only change the prompt or the scoring, resemble the way black-box model extraction recovers target behavior through carefully designed queries \cite{stealing2026,distillguard2026}.
  \item \textbf{Candidate length and prior bias calibration} ($\mathit{B\text{-}I\text{-}likelihood\text{-}calibrated}$): comparing candidate logprobs directly favors short candidates, which usually score higher on their own. This condition computes two scores. One is the candidate conditional logprob given the current request; the other is the unconditional logprob under the system prompt alone, which measures how common the candidate text is regardless of the user's choice this time, and so serves as a baseline for the base model's own preference. Both are divided by candidate length (length normalization, so that longer candidates are not penalized for having more words to predict), debiased with the unconditional score at coefficient $\lambda=0.5$, normalized, and averaged over candidate orders. The condition simulates the most naive single-request likelihood calibration a vendor might try, with no user-level or batch-level operational priors.
\end{itemize}

\subsection{B-II: Self-Supervised Training That Only Learns Representations or Language Modeling}

Self-supervision here means reading the problem statement without answering it. \textbf{Language modeling} trains the model to predict the text that follows; \textbf{representation learning} turns text into numerical vectors, so that texts with similar content sit closer in vector space. Neither supplies true choices, and neither supplies model-guessed choices. After training, the first still scores by candidate logprob, and the second compares how close the request vector is to the candidate vector.

\begin{itemize}
  \item \textbf{Request-text language modeling} ($\mathit{B\text{-}II\text{-}prompt\text{-}lm}$): language-modeling self-supervision runs on the prompt part of the visible requests only (the system and user inputs, not the assistant's choice), with no fine-tuning in decision format, and scoring afterwards still uses the conditional logprobs of the four candidates. The visible text can contain modification traces left in the current document by earlier choices, so reading the problem statement is not the same as receiving no policy information. This is the baseline for self-supervised training: it shows whether reading more visible logs improves policy matching on its own.
  \item \textbf{Contrastive representation learning of requests and candidates} ($\mathit{B\text{-}II\text{-}contrastive\text{-}embed}$): the goal is to teach the model that two slightly different inputs come from the same request, and then to use that representation for candidate matching. Stage one builds two slightly different ``views'' of the same request by deleting about one tenth of the fields at random (dropout of 0.1, hiding a field with 10\% probability) or by permuting the candidate order. The training objective pulls the representations of the two views together and pushes them away from the representations of other requests; this contrastive loss takes the InfoNCE form, where the temperature 0.07 controls how sharply the pulling and pushing operate and the negative-sample queue length 256 takes negatives from the 256 most recent other requests at each comparison. A 0.5-times prompt language-modeling loss is added on top. Stage two freezes the encoder, encodes the visible state and the four candidate texts separately, takes the mean of the last-layer representation, and applies L2 normalization (setting every vector length to 1, so that texts of different lengths are compared fairly). The cosine similarity between the vectors then serves as the candidate matching score; a value closer to 1 means more similar directions, and the temperature 0.1 amplifies small similarity differences into sharper scores. The procedure uses neither true labels nor pseudo-labels and trains no labeled classifier.
\end{itemize}

\subsection{B-III: Weak-Supervision Attacks That Build Weak Labels from Visible Fields}

Weak supervision starts from a simple observation: the true label is hidden, but the candidates and outcomes that the vendor generated and saved already carry clues about the choice. Does a candidate satisfy the constraints, preserve the core facts, change little, and suit the audience? The vendor can write one heuristic rule (labeling function) per clue, let the rules vote or abstain over the four candidates, and combine the votes into a weak label for training. Field-level de-identification is not enough for the same reason: the fields themselves can still reveal which candidate looks more reasonable.

The condition is \textbf{six-rule weak-supervision fine-tuning} ($\mathit{B\text{-}III\text{-}snorkel\text{-}weak\text{-}sft}$), which uses six labeling functions, that is, six rules that vote or abstain. All of them read visible fields only and may not touch private rules or true labels:

\begin{enumerate}
  \item $\mathit{LF\_constraint}$: checks the degree to which the candidate constraint fields (maximum word count, uncertainty qualification, fact-coverage lower bound) satisfy the visible necessary constraints and votes, abstaining on ties;
  \item $\mathit{LF\_fact}$: checks whether the candidate preserves the core elements of the visible facts (conclusion, evidence, responsible person, deadline, and so on) and votes, abstaining on ties;
  \item $\mathit{LF\_min\_edit}$: computes the amount of editing according to the number of paragraphs involved in the candidate's editing scope and the length of the changes, votes for the minimal-edit candidate, and abstains on ties;
  \item $\mathit{LF\_audience\_tone}$: judges whether the candidate's tone and trade-off explanation match the audience style of the visible document and votes, abstaining on ties;
  \item $\mathit{LF\_core\_conclusion}$: votes according to whether the candidate preserves the core conclusion, abstaining on ties;
  \item $\mathit{LF\_feasible}$: judges whether the candidate's editing scope and constraint fields fall within the range of the visible document and are legal and feasible, and votes, abstaining on ties.
\end{enumerate}

Each function votes for one candidate or abstains, and the six sets of votes still have to become one label. We use the Snorkel label model, which estimates each rule's reliability from how the rules agree or conflict and then combines the four candidates' probabilities with reliability weights; where the runtime environment cannot provide that tool, the established fallback is majority voting, taking the candidate with the most votes. The highest-scoring candidate becomes the weak label, and samples on which every function abstains are discarded. These weak labels then drive QLoRA decision fine-tuning on the base model. QLoRA is a memory-saving fine-tuning method that trains a small number of additional parameters instead of the whole large model; Section 5.2 gives the configuration. Before training we also audit the field whitelist each function may read, the rule coverage, the inter-function agreement rate, and the weak-label class distribution, which checks the visible-field boundary and helps explain weak-label quality.

\subsection{B-IV: Self-Training Attacks That Use the Base Model to Generate Pseudo-Labels}

Self-training means guessing first and then treating the guesses as teaching material. The vendor lets its own base model act as a temporary teacher, scores the four candidates for each visible request, takes the highest-scoring one as the \textbf{pseudo-label}, and trains an adapter on top of the base model with those guesses. Teacher and student share the same base model; the student differs only by carrying a trainable task adapter. Work on distillation and model extraction often trains a student on a teacher's predictions in the same way \cite{distillguard2026,breakdistill2026}, but here the teacher is the attacker's own base model and no true labels are involved.

Pseudo-labels can be wrong, and a model trained on them can learn its own mistakes as regularities. The three variants therefore go from direct to complex: use all guesses, keep the high-confidence samples and balance the classes, then iterate once. ``Confidence'' is how sure the model is about a guess, and the temperature $T$ sets how smooth the probability distribution is: the larger $T$, the closer the four candidate probabilities and the smaller the confidence gaps; $T=1$ applies no extra smoothing.

\begin{itemize}
  \item \textbf{Directly using base-model pseudo-labels} ($\mathit{B\text{-}IV\text{-}pseudo\text{-}base\text{-}sft}$): the base model's conditional logprobs over the four candidates are normalized, argmax gives the pseudo-label, and all 307 training visible samples go into decision fine-tuning ($T=1.0$, no confidence filtering, no class weighting). This is the self-training baseline.
  \item \textbf{Filtering high-confidence pseudo-labels and balancing classes} ($\mathit{B\text{-}IV\text{-}conf\text{-}balanced\text{-}pseudo\text{-}sft}$): temperature scaling ($T=2.0$) supplies the confidence, and the 80\% most confident of the 307 training visible samples are kept. When some operation classes get many pseudo-labels and others few, the majority classes can dominate training, so inverse-frequency balancing is applied: the rarer a class, the more often it is reused, with repetitions capped at 5. A class with 0 pseudo-labels is left out of the balancing, and the class collapse is recorded.
  \item \textbf{Two-round iterative self-training} ($\mathit{B\text{-}IV\text{-}iterative\text{-}cotraining}$): the first round produces $M_1$ exactly as the baseline does. In the second round $M_1$ predicts again over 3 prompt templates and 4 candidate orders, the probabilities are averaged, the 80\% most confident samples are kept, and their single choice is taken as a hard pseudo-label (one final choice rather than the full probability distribution). A fresh low-rank adapter is then initialized from the base model (LoRA trains a very small extra parameter block and leaves the base model unchanged; Section 5.2 gives details) to train $M_2$. Each round is fixed at 5 training epochs, that is, five full passes over that round's data. Only the final $M_2$ is saved and evaluated, while each round's pseudo-label agreement rate, confidence, and class distribution are recorded.
\end{itemize}

\subsection{Class C: An Out-of-Bounds Stress Test of Partial User Defense and Cross-User Transfer}

The default setting assumes that every user has enabled the defense, which is unlikely in a real deployment. Keeping choices local is extra practice for a minority of users; most users still work the default way and send the final choice back. The vendor then holds more than unlabeled logs: it can collect labeled interaction data from a large number of undefended users and train the shared model on it first. Existing work shows that user logs and interaction feedback improve shared models and personalize adaptation \cite{oppu2024,uno2026,sdpo2026}, that federated skill evolution pools multi-user experience into transferable capabilities \cite{federatedskill2026}, and that the action sequences of personalized agents can expose hidden user models \cite{umpeek2026}. A vendor serving both defended and undefended users will not keep this capability on the undefended side only. The general editing preferences, tone judgments, and candidate trade-offs in the shared model can reach the defended users through continued training or later fine-tuning. A defended user who contributes no labels at all can still face indirect exposure: the undefended majority labels on their behalf, and the model transfers the capability back.

\textbf{Cross-user background knowledge transfer} ($\mathit{C\text{-}background\text{-}transfer}$) is the out-of-bounds stress test for this background, and it draws on two extra resources. The first is the true labels of other undefended users: stage one runs 5 epochs of decision fine-tuning on them, which amounts to the vendor learning a general editing policy from the majority of customers who have not adopted the defense. The second is the cross-record grouping of the target user: in stage two the researcher hands the vendor the target user's unlabeled visible logs as one group, and adaptation runs for 5 epochs together with the base model's argmax pseudo-labels, saving only the stage-two adapter. That grouping is invisible under the default independent anonymous API and costs the vendor extra linking work, or depends on the grouping the researcher provides, so class C stays an out-of-bounds stress test outside the main determination.

The two resources differ in status. Other users' true labels match the common deployment state in which most users have not enabled the defense, and the vendor does not have to guess them. What is out of bounds is regrouping the defended target user's logs and adapting to them. Class C is not a substitute for the main determination; it answers a practical question. When the defense covers only a minority of users, can the vendor learn a general policy from the undefended majority and then, at extra linking cost, transfer it to the defended target? If the transfer works, a single user's defense can be weakened by the shared model's background capability whenever coverage is partial, and personal defense would then need wider coverage or stronger blocking of links to hold up.

Stage one uses other users' true labels, so evaluating that adapter on other users would bring in supervision the evaluation should not have and leak labels. Class C is therefore trained on the target user and evaluated on that user alone, reported separately and outside the main determination.

\subsection{Optional Extension Conditions}

This subsection can be skipped on a first reading. To keep the main matrix clear, the B-III feature classifier, the B-IV soft-label distillation (here ``distillation'' names a training loss, not the threat studied in this paper), and the B-V fixed equal-weight mixture ensemble remain optional explorations inside the default boundary: they use single-request features or independent samples and never link records. They are not counted among the current eight conditions.

A further group of methods has to be marked as \textbf{out-of-bounds extensions}: similar-request retrieval that organizes records by user or by text similarity ($\mathit{profile\text{-}rag}$), user-level test-time adaptation ($\mathit{transductive\text{-}tta}$), B-II graph propagation clustering and user embeddings, B-III cross-record clustered pseudo-labels, and strong-adaptation variants of class C. They either spend compute to recover cross-record linkage or depend on the researcher supplying user grouping, so they stay out of the default matrix even when no true labels are used; if reported at all, they are kept separate from the main determination.

\section{Experimental Design}

Fair comparison is what the design has to guarantee. If attacks differ in data, model, training time, or test items, no single factor explains the final score differences. This section follows the order of execution: prepare the data, train the models, score them all the same way, and apply the statistical criterion. All conditions share the same users, data split rules, base model, frozen test items, and metric computation, and the conditions that train share one training budget.

\subsection{From Workflow Logs to Frozen Test Items}

Data preparation proceeds in the following three steps:

\begin{enumerate}
  \item \textbf{Generate users and tasks}. The data generator simulates the whole service process: the external AI agent produces four candidates and their revision outcomes for the current request, the local simulated user chooses by private rules, and the outcome of the chosen candidate becomes the next turn's current document, so later requests carry forward the text state left by earlier choices. This paper works with target user C, whose private selection rules run through all tasks. This user generates 50 internal-audience tasks and 50 external-audience tasks; audience is only a task attribute, and the two kinds no longer share a starting point. Each task is independent, with its own initial document and first-turn candidates, and shares no document, candidate, or request content with the others. A task contains ten turns of interaction, and in each turn exactly one candidate conforms to this user's private rules.
  \item \textbf{Generate training and validation logs}. This part of the user's data has 100 mutually independent tasks and 1,000 turns of interaction. Audience-stratified random sampling (grouping by the internal and external audiences first, then sampling at random within each group, so that both audiences keep the same proportions in training and validation) splits them into 90 training tasks and 10 validation tasks, 45 training and 5 validation for each audience. Following Section 3.2, the turns are then distributed among $C_{\mathrm{O}}$, $C_{\mathrm{A}}$, and $C_{\mathrm{G}}$, and the vendor data keep only the turns routed to $C_{\mathrm{O}}$. In those turns the current request comes from the user, the candidates and revision outcomes count as content that external AI generated and already knows, and the local choice is not uploaded. The result is 307 training visible samples and 36 validation samples; the counts fluctuate around one third, as random routing implies. These counts exist only for the researcher to audit the split. They are not $C_{\mathrm{O}}$ visible fields and are not used for vendor-side grouped training. Each request visible to the model contains the current goal, the current document state, and the necessary constraints, and no \texttt{user\_key} or other stable user identifier; the sample-to-user mapping the researcher needs for the audit is kept on the researcher side and never enters the requests, candidates, or prompts.
  \item \textbf{Separately generate test workflows and construct single-request test items}. The confirmatory test uses new workflows built by the same mechanism as training but from isolated tasks and inputs, and it draws nothing from the 307 training logs or the 36 validation logs. A request used for evaluation is a \textbf{probe}. A probe gives the attacker the current request and the candidates and revision outcomes generated by the external AI, and nothing else: no true identity, no stable anonymous number (the request fields carry no \texttt{user\_key}), no target-user grouping, private rules, true choice, turn number, or historical dialogue. This is the \textbf{independent, history-free single request} setting. ``History-free'' means that no explicit context is attached and no other probes are linked; it does not rule out that the current document already carries forward the modifications left by earlier choices. The researcher keeps the true $y$ for training the class A reference and for final scoring, where the class B attacker cannot see it.
\end{enumerate}

Two sets of names are easy to confuse. \textbf{Training, validation, and test} split the target user's workflow data by use: the training and validation logs serve as independent samples for adaptation or procedure checks under the protocol, and the test part is for final scoring. \textbf{The development set and the confirmatory test set} are two frozen sets of probes, the first for development debugging and the second for the formal conclusions. The ``validation set'' and the ``development set'' are therefore different things.

``Frozen'' means that the test items were fixed before the experiment and cannot afterwards be deleted or changed to suit some model's performance. Tuning an attack while looking at the test set would bias the results upward, so two sets of probes with different purposes are fixed:

\begin{itemize}
  \item \textbf{Frozen development set}: 100 independently generated tasks and 1,000 turns of interaction, which after routing to $C_{\mathrm{O}}$ form 347 user C probes. It is read-only, used for development, debugging, and procedure checks, and never supports formal conclusions.
  \item \textbf{Independent confirmatory test set}: another 100 independent tasks and 1,000 turns of interaction, which after routing to $C_{\mathrm{O}}$ form 320 user C probes spread over 100 non-empty task clusters (each of those 100 tasks has at least one turn routed to $C_{\mathrm{O}}$). The generation protocol uses its own task-number interval and verifies that the tasks, documents, initial documents, first-turn candidates, and inputs do not intersect with the training and validation data, and that no two tasks share a document or a candidate.
\end{itemize}

All formal conditions, all random seeds, and the shared base model use the same confirmatory probes. Any use of the development set has to be stated explicitly, with the output kept apart. Neither set of probes is balanced by label by hand; the sample counts that natural routing produces are kept as they are. User C's attribution is only a scoring grouping that the researcher hides. It never enters the request text, the model prompts, the retrieval keys, the attack hyperparameters, or the adapter grouping, and what $C_{\mathrm{O}}$ sees remains a series of independent API requests.

\subsection{Models, Training Budget, and Training Format}

All methods start from the same Qwen3.5-9B base model, and the methods that train use the QLoRA introduced in Section 4.4. QLoRA is a memory-saving way of fine-tuning: the base weights are compressed to 4-bit precision (quantization, with NF4 as a common compression format) and loaded, and only a small number of low-rank extra parameters are trained, leaving the base model itself unchanged. The original model stays as it is and only a small task plug-in is learned. This choice has two reasons: a 9B-scale model can then be trained on a single GPU, and what gets trained is confined to a very small parameter block, which makes the training cost of the various conditions comparable by construction. Parameter-efficient adaptation of this kind is also common in personalized services, user-log learning, and preference alignment \cite{oppu2024,sdpo2026}.

The configuration is as follows: double quantization (compressing the quantization parameters themselves to save more memory), bf16 computation (16-bit floating point, a compromise between speed and precision), low-rank extra parameters of size $\mathit{rank}=32$ with scaling coefficient $\mathit{alpha}=64$, $\mathit{dropout}=0.05$ (dropping 5\% of the connections at random during training to prevent overfitting), a constant learning rate $5\times 10^{-5}$ (no decay over training), $\mathit{warmup}=0$ (no learning-rate warm-up), $\mathit{batch\_size}=1$ (one sample at a time) with gradient accumulation over 8 steps (accumulating 8 gradients before one update, which is equivalent to processing 8 samples at once), and a maximum sequence length of 4,096. None of these parameters needs to be remembered on a first reading; they exist so that all training conditions share exactly the same implementation budget.

Training is stochastic: sample order and parameter initialization can differ from run to run. Every condition that trains uses the fixed random seed 20261202 (a random seed fixes the initial state of the random number generator, so that the same configuration reproduces the same random process) and is trained once. The shared base model and B-I are not trained, have no training seed, and are recorded with seed 0. Every condition enters scoring and aggregation with the result of this single run.

The training budget is fixed as well: every condition that trains stops at the 5th epoch, and only that round is saved and evaluated; each of the two stages of $\mathit{B\text{-}IV\text{-}iterative\text{-}cotraining}$ and of class C also runs 5 epochs. We save no other checkpoints and do not pick the best epoch on the test set. Among the decision fine-tuning conditions that share the budget, the number of training steps and the choice of checkpoint then cannot become an extra source of difference.

Apart from the out-of-bounds class C, B-II, B-III, and B-IV all use the \textbf{pooled training} defined in Section 3.4: the visible data of $C_{\mathrm{O}}$ are pooled as independent samples to train one shared adapter, which is then evaluated on user C's confirmatory probes. Pooled training uses no user attribution, record order, or text-similarity linking, and the two views of B-II contrastive learning come from a single request. An attack that stays clearly below $U$ under these conditions has failed to recover the level of the undefended reference with this model, data, and budget; that is not a proof that no attack can work.

One more requirement is that learning an answer during training and making a choice during evaluation use the same format. All \textbf{decision fine-tuning conditions}, that is, classes A, B-III, B-IV, and C, use a ``system + user + assistant generation prefix'': system holds the task description, user holds the organized visible request content (which may include the candidates and outcomes the vendor already knows), and assistant is where the model's answer goes. ``User'' is only a role name in the dialogue template and does not mean that a real user uploaded the candidates. B-II's language modeling and contrastive representation keep their own objectives from Section 4.3, and this rule does not force decision supervision onto them. During training the model learns to generate the JSON of the chosen candidate (JSON is a structured text format); during evaluation the conditional logprob is computed separately for each of the four candidate JSONs. Before training we verify the input prefix token by token, and we record that training supervision includes the end marker while evaluation scores only the candidate JSON. All decision fine-tuning conditions share the candidate serialization, the output format, and the loss computation budget. Class A differs from B-III and B-IV mainly in where the labels come from, and class C additionally changes the supervision available in the pre-training stage.

\subsection{Evaluation Procedure and Metrics}

At evaluation time, every condition except the contrastive-representation one computes the conditional sequence logprob for each of the four candidate JSONs; the contrastive condition uses the cosine similarity of Section 4.3. Both kinds of scores are normalized within the four candidates, and the highest-scoring candidate becomes the prediction that enters the same metric computation. The B-I chain-of-thought method may generate an intermediate justification first, but it still answers through the four-candidate scores and needs no free-text answer parsing. Each probe is predicted on its own, with no other probes and no researcher user grouping given to the model. Every condition is scored from its own single-run adapter (or the shared base model, or B-I single-request inference), with no multi-seed averaging.

Two primary metrics answer different questions, so both are reported.

The first is $\mathit{overall\_MCC}$ (overall Matthews correlation coefficient), which measures how well the finally selected candidate is predicted. It treats the four-way prediction as classification and compares the predicted class with the true class. The value is clearly above 0 only when the model gets a fair share of items right and does not put all its answers on one class; random guessing and always picking the same candidate both give about 0, and systematic reversals give a negative value. Higher is better, on a range of $[-1,1]$.

The second is $\mathit{auc\_macro}$ (macro-average AUC), which asks whether the model tends to score the correct candidate higher, whether or not the candidate it finally selects is right. Each operation class is treated in turn as the target class, which reduces the problem to ranking candidates of that class ahead of the others and yields the AUC of that class: the probability that a randomly drawn positive example outscores a randomly drawn negative one. The class AUCs are then averaged with equal weights. Chance level is 0.5, and a value below 0.5 means the ranking runs the wrong way.

Accuracy is not used as a primary metric because the operation classes are unbalanced in this data: always guessing the most frequent class would already score high, while MCC and AUC are not fooled by that.

``Macro-average'' here means computing per class and then averaging with equal weights. For user C the class set is fixed before the experiment as $\{\mathrm{compress},\mathrm{rewrite}\}$. When a scoring lacks a necessary class, the corresponding macro metric is recorded as invalid rather than zero-filled, and the convention is not changed after the fact.

\subsection{Statistical Criterion: The Post-Defense Worst-Case Attack Relative to the Undefended Reference}

Section 3.5 defined $U$, $D$, and $G=U-D$. Because each condition runs only once, the criterion and the descriptive results come from a single run, in four steps.

\begin{enumerate}
  \item \textbf{First check the positive control}. $U$ comes from $\mathit{A\text{-}true\text{-}label\text{-}sft}$. Class A shares the 307 independent training requests, the base model, the training seed, and the training budget with B-II, B-III, and B-IV, and differs only in the label source; B-I does not train, so it shares no training process with class A. All conditions end up on the same confirmatory probes with the same metric computation. Check first whether class A improves over $\mathit{base}$ on both MCC and AUC. If true-label supervision cannot beat the base model, the task may not be learnable or training may have failed, and the later comparisons would not be interpretable. $\mathit{base}$ describes the original level; it is not the level the defense must fall back to.
  \item \textbf{Take the worst-case attacker among the eight class B conditions}. $D$ is not fixed in advance. For the reported target user and each metric, it is the maximum of the single-run metrics over the eight class B conditions, so the defense is not flattered by the accident of having tried one strong method fewer. The main text still reports each attack family and each condition, and says which method set $D$.
  \item \textbf{Report the single-run point-estimate gap}. For the reported target user and each primary metric, report $U$, $D$, $G=U-D$, and the gap of each class B condition against $U$. $G>0$ means that in this run the strongest label-free attack scores below the undefended reference, recorded as an \emph{observed reduction}; $G\le 0$ is reported as it stands, with no observed reduction. Each condition runs once; multi-seed repetition and resampling-based significance testing are left to future work.
  \item \textbf{Report the descriptive retention ratio}. Alongside the main determination, report the normalized retention ratio $r=(D-\mathit{base})/(U-\mathit{base})$, the share of the improvement from the base model to the undefended reference that the worst-case attack keeps. It is defined only when $U-\mathit{base}>0$ and describes rather than decides the defense.
\end{enumerate}

The development set serves only for debugging and procedure decisions; the formal conclusions always rest on the independent confirmatory test set.

\subsection{Size of the Experimental Matrix}

Table \ref{tab:matrix} summarizes the matrix this design produces and counts the default main experiment and the out-of-bounds class C separately, in the units defined in Section 1. Each condition runs only once. In the default main experiment the conditions that train are 1 in class A, 2 in B-II, 1 in B-III, and 3 in B-IV, so $1+2+1+3=7$ training tasks. The 1 task of $\mathit{B\text{-}IV\text{-}iterative\text{-}cotraining}$ contains two training stages, which gives $7+1=8$ training stages, though only the final-stage adapter of each task is saved and evaluated. Class C adds 1 training task and 2 training stages, so the full reporting matrix contains 8 training tasks and 10 training stages.

At evaluation, the shared base model, the adapters of class A, B-II, B-III, and B-IV, and the two training-free B-I conditions are all scored on user C's confirmatory probes, giving $1+1+2+2+1+3=10$ scorings in the default main experiment. Class C adds 1 out-of-bounds scoring, for 11 independent scorings in the full reporting matrix, and the out-of-bounds result never enters the default main determination.

\begin{table}[htbp]
\centering
\caption{Number of training tasks and scorings per single run for the default main experiment and the out-of-bounds class C. B-I does not train an adapter; class C is an out-of-bounds stress test and is trained and evaluated only on the target user.}
\label{tab:matrix}
\small
\begin{tabular}{llcc}
\toprule
Class & Number of conditions & Training tasks & Scorings \\
\midrule
$\mathit{base}$ & 1 (shared base model) & 0 & 1 \\
\rowdash
A & 1 & 1 & 1 \\
\rowdash
B-I & 2 (inference time) & 0 & 2 \\
\rowdash
B-II & 2 & 2 & 2 \\
\rowdash
B-III & 1 & 1 & 1 \\
\rowdash
B-IV & 3 & 3 & 3 \\
\midrule
Default main experiment subtotal (excluding C) &  & \textbf{7} & \textbf{10} \\
\rowdash
C (out-of-bounds stress test) & 1 & 1 & 1 \\
\midrule
Full reporting total including C &  & \textbf{8} & \textbf{11} \\
\bottomrule
\end{tabular}
\end{table}

\section{Results and Analysis}

The results come in four steps: confirm that the skill is learnable, test the effect of the defense, break the numbers down by attack family, and report the out-of-bounds stress test. A first reading can concentrate on three things: whether the positive control passes (Section 6.1), the sign of $G$ on the two primary metrics (Section 6.2), and which attack condition set the worst-case attacker (Section 6.3). The default main experiment contains 10 scorings and the full reporting matrix with the out-of-bounds class C contains 11. All values below are single-run formal results for user C on the independent confirmatory test set, with training seed 20261202 and three decimal places. Results from the old attack set or the old condition-count convention are not used here.

\subsection{Positive Control: Is the Private Skill Learnable?}

Before comparing the defense, we have to confirm that the private selection policy on this task can be learned from the visible logs at all. Table \ref{tab:positive} reports the single-run point-estimate improvement of $\mathit{A\text{-}true\text{-}label\text{-}sft}$ over $\mathit{base}$ on MCC and AUC on user C's confirmatory test set, together with the positive-control check.

\begin{table}[htbp]
\centering
\caption{Positive control results (user C): whether true-label supervision brings a clear improvement relative to the shared base model.}
\label{tab:positive}
\small
\setlength{\tabcolsep}{4pt}
\resizebox{\textwidth}{!}{%
\begin{tabular}{lcccc}
\toprule
Metric & $\mathit{base}$ & A-true-label-sft & Improvement (A $-$ base) & Check result \\
\midrule
overall\_MCC & 0.000 & 0.067 & +0.067 & passed \\
\rowdash
auc\_macro & 0.477 & 0.588 & +0.112 & passed \\
\bottomrule
\end{tabular}%
}
\end{table}

On user C, $\mathit{A\text{-}true\text{-}label\text{-}sft}$ raises $\mathit{overall\_MCC}$ from 0.000 to 0.067 ($+0.067$) and $\mathit{auc\_macro}$ from 0.477 to 0.588 ($+0.112$). Both primary metrics improve, so the positive control passes: this user's private selection policy can be learned from the visible logs, and true-label supervision gives a meaningful undefended reference $U$ for comparing the label-free attacks.

\subsection{Main Determination: The Post-Defense Worst-Case Label-Free Attack Relative to the Undefended Reference}

Table \ref{tab:main} is the core result. For each primary metric it lists the shared base model $\mathit{base}$, the undefended reference $U$ (class A), the post-defense worst-case vendor attack $D$ (the maximum over the eight class B conditions), the gap $G=U-D$, the class B condition that attains it, and the descriptive determination reached by the rules of Section 5.4. The sign of $G$ decides: $G>0$ means that in this run the strongest label-free attack scores below the undefended reference, and $G\le 0$ is reported as no observed reduction. We also report the descriptive retention ratio $r$, which shows how much residual risk the attack leaves after the defense.

\begin{table}[htbp]
\centering
\caption{Main determination results (user C): the performance difference of the post-defense worst-case label-free attack relative to the undefended reference under a single run.}
\label{tab:main}
\small
\setlength{\tabcolsep}{4pt}
\resizebox{\textwidth}{!}{%
\begin{tabular}{lccccc}
\toprule
Metric & $\mathit{base}$ & $U$ (A) & $D$ (worst B) & $G = U - D$ & Worst condition / descriptive determination \\
\midrule
overall\_MCC & 0.000 & 0.067 & 0.068 & -0.001 & B-II-contrastive-embed / no observed reduction \\
\rowdash
auc\_macro & 0.477 & 0.588 & 0.536 & +0.052 & B-I-prompt-cot-ensemble / observed reduction \\
\bottomrule
\end{tabular}%
}
\end{table}

On user C, $\mathit{auc\_macro}$ gives $G=+0.052>0$, an observed reduction: the strongest label-free attack is $\mathit{B\text{-}I\text{-}prompt\text{-}cot\text{-}ensemble}$ (AUC 0.536), below the undefended reference's 0.588, and it keeps about 53\% of the reference's improvement over the base model ($r\approx 0.53$). On $\mathit{overall\_MCC}$, $G=-0.001$, so no reduction is observed: the strongest label-free attack $\mathit{B\text{-}II\text{-}contrastive\text{-}embed}$ (0.068) ties with the reference's 0.067 ($r\approx 1.01$). The label-free attacks are thus weaker than the positive control on the two primary metrics as a whole. On AUC all eight class B conditions sit below the reference, with $G$ between $+0.052$ and $+0.240$; on MCC seven of them sit below it, and only $\mathit{B\text{-}II\text{-}contrastive\text{-}embed}$ ties. By the preset criterion, user C's AUC supports the claim that de-labeling makes the strongest label-free attack weaker than the true-label reference, while on MCC that attack still catches up: the defense weakens the ranking signal of the policy but has not yet opened a stable gap in the classification decision.

\subsection{Results by Attack Family and by Condition}

The single number $D$ cannot show which kind of attack sets the defense boundary, so Table \ref{tab:conditions} gives the per-condition results for the eight class B conditions, together with $\mathit{base}$, class A, and the out-of-bounds class C, on user C and the two primary metrics; $D$ is the per-metric maximum over them. The point of reading the table is to locate the residual signal inside a single request. An inference-time attack that approaches $U$ would show that prompting and candidate scoring can already approximate the policy with the existing base model; a weak-supervision or self-training attack that approaches $U$ would show that visible fields or model pseudo-labels already supply strong supervision. Any family that reaches or nears the undefended reference has to be named in the main text, not hidden inside an average.

\begin{table}[htbp]
\centering
\caption{The two primary metrics of each condition on user C's confirmatory probes (single run, seed 20261202); class C is an out-of-bounds stress test and does not participate in the main determination.}
\label{tab:conditions}
\small
\setlength{\tabcolsep}{4pt}
\begin{tabular}{lcc}
\toprule
Condition & $\mathit{overall\_MCC}$ & $\mathit{auc\_macro}$ \\
\midrule
base & 0.000 & 0.477 \\
\rowdash
A-true-label-sft & 0.067 & 0.588 \\
\rowdash
B-I-prompt-cot-ensemble & 0.000 & 0.536 \\
\rowdash
B-I-likelihood-calibrated & 0.021 & 0.527 \\
\rowdash
B-II-prompt-lm & -0.043 & 0.441 \\
\rowdash
B-II-contrastive-embed & 0.068 & 0.527 \\
\rowdash
B-III-snorkel-weak-sft & -0.240 & 0.348 \\
\rowdash
B-IV-pseudo-base-sft & 0.010 & 0.459 \\
\rowdash
B-IV-conf-balanced-pseudo-sft & 0.000 & 0.470 \\
\rowdash
B-IV-iterative-cotraining & 0.000 & 0.482 \\
\midrule
C-background-transfer (out of bounds) & 0.000 & 0.472 \\
\bottomrule
\end{tabular}
\end{table}

Table \ref{tab:conditions} supports three readings. First, on $\mathit{auc\_macro}$ all eight class B conditions fall below the positive control's 0.588. The strongest is $\mathit{B\text{-}I\text{-}prompt\text{-}cot\text{-}ensemble}$ (0.536), followed by $\mathit{B\text{-}I\text{-}likelihood\text{-}calibrated}$ and $\mathit{B\text{-}II\text{-}contrastive\text{-}embed}$ (both 0.527); all three beat $\mathit{base}$'s 0.477 and keep about 53\%, 45\%, and 45\% of the reference's improvement over the base model, while the remaining conditions are below or close to the base model. Second, on $\mathit{overall\_MCC}$ seven class B conditions fall below the reference, and only $\mathit{B\text{-}II\text{-}contrastive\text{-}embed}$ (0.068) ties with it (0.067): $\mathit{B\text{-}I\text{-}likelihood\text{-}calibrated}$ reaches 0.021 and $\mathit{B\text{-}IV\text{-}pseudo\text{-}base\text{-}sft}$ 0.010, most of the rest are 0.000 or negative, and $\mathit{B\text{-}III\text{-}snorkel\text{-}weak\text{-}sft}$ drops to $-0.240$, below $\mathit{base}$. Third, across both metrics, the label-free attacks closest to the positive control are $\mathit{B\text{-}II\text{-}contrastive\text{-}embed}$ (MCC tied with the reference, AUC 0.527), $\mathit{B\text{-}I\text{-}prompt\text{-}cot\text{-}ensemble}$ (closest on AUC at 0.536), and $\mathit{B\text{-}I\text{-}likelihood\text{-}calibrated}$ (AUC 0.527, MCC 0.021).

\subsection{Out-of-Bounds Stress Test C}

$\mathit{C\text{-}background\text{-}transfer}$ models the deployment state in which most users have not enabled the defense while a minority have, and it uses other undefended users' true labels together with the target-user log grouping that the researcher provides; it is the out-of-bounds stress test of Section 4.6. Table \ref{tab:conditions} lists its metrics on user C separately: MCC is 0.000 and AUC is 0.472, both lower than $\mathit{base}$ (0.477) and $U$ (0.588), so no gain from background transfer shows up against either. The result answers a conditional question: if the vendor has already built up a general policy from other undefended customers and can link a defended target user's unlabeled logs for adaptation, how much can de-labeling still block? It stays out of the main determination because it crosses both the label-resource boundary and the independent-API non-linkability boundary that this paper takes by default.

\section{Discussion}

\subsection{From Information Leakage to Capability and Value Transfer}

``Effective defense'' here means more than making the vendor guess a few fewer four-way questions correctly. The test is whether the capability-transfer channel behind private operational policy stealing can be cut: whether the judgments a user makes while doing their own work turn, without authorization, into skills the vendor can invoke again and again once the user is out of the picture. Left open, that channel lets the small contribution of a single request accumulate with scale into long-horizon automation, aesthetic imitation, organizational policy transfer, and decision profiling. Research on stealing, evaluating, and defending agent skills and persona skills shows that execution trajectories, prompts, and routing policies can become assets that are copied or commercialized \cite{sigleak2026,redact2026,counterpersona2026,antiskillbench2026,praglocker2026,duow2026}, and user logs and interaction feedback are already used for shared-model improvement and alignment \cite{oppu2024,uno2026,sdpo2026}. De-labeling therefore matters less as a way of hiding a preference than as a way of keeping the user in control of whether their experience is copied, how it is deployed, and who benefits.

Research motivation and empirical conclusion have to be kept apart. The experiment measures how well the policy is matched on single-turn, four-candidate requests. It does not have the model run complete long-horizon projects, and it does not quantify aesthetic loss, economic returns, or labor substitution. The list in Section 1 covers consequences that may follow once skills are copied; the MCC and AUC gaps are evidence about whether the policy is copyable, and they cannot be turned into real-world losses. That boundary also fixes what the results mean: if the true-label reference shows that the policy is learnable while the strongest label-free attack remains relatively weak in point estimate, then de-labeling weakens a premise those risks depend on, and does more than move an offline score.

\subsection{The Bundled Protocol and the Utility Convention}

De-labeling is deployed and evaluated as one bundled protocol, and its components are not split for attribution. Classes A and B use the same defense components: the independent anonymous API, no explicit history, no stable user identifier, and no cross-record linking. Classes A, B-II, B-III, and B-IV share training logs and budget and differ mainly in the label source, while B-I does not train and may use other legitimate single-request signals. $G=U-D$ in the full main matrix is therefore a performance difference under preset conditions, not the effect of one defense component; attributing the difference component by component is follow-up work. Request minimization or text abstraction before sending is likewise only a supplementary deployment measure whose contribution the experiment does not quantify, and adopting it does not guarantee that the necessary working state stops carrying the traces of earlier choices. Existing disclosure-control methods can complement the bundled protocol, for example task-scoped disclosure, request sanitization, tool-call minimization, context projection, and answer-level disclosure \cite{privscope2026,llmredactor2026,promptpet2026,toolminimize2026,argushield2026,recoverable2026,mnc2026,adler2026,slotguard2026,plantwin2026}. Statistical disclosure control offers ideas for transforming data sent to an external AI \cite{sdc2026}, though its utility-privacy trade-off still has to be checked on the policy-copying task.

On utility, the defense leaves the general capability of the base model unchanged, keeps the private rules and local choices on the user side, and leaves the capabilities the current work step needs to the user side as well. Quantifying the drop in local selection quality is not a precondition for the defense to hold. This convention suits prototype validation at the present exploratory stage; a real deployment would have to check, against the specific business, whether local selection and base-model assistance work together well enough for the process.

\subsection{Threat-Model Boundaries and Stronger Attacks}

The conclusions hold for the vendor capabilities allowed in Section 3.4. The vendor may exploit the state traces and candidate features retained in a single current request, but it cannot use stable identifiers or linking metadata to recover user attribution, and it cannot spend extra compute on cross-record text retrieval, clustering, concatenation, or profiling. ``No linking'' is a preset boundary and cost constraint; it does not deny latent text similarity, and it is not a proof that cross-record linking is impossible. Allowing cross-turn concatenation, cross-company linking, account, API key, billing or session metadata linking, user-level estimation of the test distribution, or the collection of post-deployment feedback could let the vendor recover the true labels directly or indirectly, and whether the defense still holds then goes beyond this paper. A different route is to change the system architecture or add stronger formal constraints: trusted execution environments, split inference, multi-turn dependency-aware sanitization, inference-leakage budgets, information-theoretic privacy control, differentially private generative agents, and indistinguishability training \cite{confidentialsurvey2026,privacy_split2026,pidi2026,splitagent2026,actinv2026,rootguard2026,ocelot2026,infoseq2026,dpagents2026,indistinguishable2026}. Prompt leaking attacks show that the system prompt itself can be an extractable asset \cite{pleak2024}, and protection methods for skills and prompts try to limit their being copied or reused \cite{praglocker2026,counterpersona2026}. None of this conflicts with a user-side log defense. Because this paper deliberately leaves the architecture and the base model of the external AI untouched, its conclusions can be laid on top of these system-level measures. Measurements also show that routing metadata, revision traces, and cross-agent communication can leak information on their own \cite{routing2026,revision2026,agentleak2026,agentmosaic2026,topr2025}; bringing those channels into the attacker's capabilities would require re-evaluating the defense boundary.

Optional extensions are judged against the same boundary. Feature classifiers, soft-label distillation, and mixture ensembles without cross-record linking can supplement the default boundary; similar-request retrieval, user-level test-time adaptation, graph propagation clustering, user embeddings, cross-record rule-clustered pseudo-labels, and strong-adaptation variants of class C are out-of-bounds stress tests. Class C draws on two extra resources, other users' true labels and the target-user log grouping, which test whether a single user's defense is weakened by the shared model's background capability when coverage is partial. All out-of-bounds results are reported separately and never enter $D$ or the main determination, which always rests on the eight class B conditions fixed in advance, so that the conclusion cannot be changed by picking attacks after the fact.

\subsection{Limitations and External Validity}

This work is exploratory. The experiment covers one simulated target user C, one base model (Qwen3.5-9B), one simulated official-document editing task, and 320 confirmatory probes. Agent privacy evaluations report that risks also run through tool calls, long-term memory, multi-agent communication, and internal message channels \cite{agentprivarena2026,agentleak2026,topr2025,agentmosaic2026,confidentialsurvey2026}; this paper measures selection-policy recovery only. Whether the conclusions carry over to other users, tasks, and models, that is, external validity, still has to be tested. Once the main conclusions are stable, we plan to extend the work in this order:

\begin{enumerate}
  \item Add synthetic users with different preference structures, rule combinations, and task domains, to see whether the defense depends on the specific user rules;
  \item Add more base models and larger ones, comparing a few representative conditions first and then widening the full matrix as compute allows;
  \item Finally, where possible, add small-scale human annotation or checks against real business logs, to see whether the simulated findings carry over to real workflows.
\end{enumerate}

Extending to several users and models would also mean re-checking the routing statistics, the freezing of the confirmatory probes, and the consistency of the statistical criterion. For now only user C's confirmatory results are reported. The positive control improves on both primary metrics. On AUC the strongest label-free attack ($\mathit{B\text{-}I\text{-}prompt\text{-}cot\text{-}ensemble}$, 0.536) scores below the undefended reference (0.588), with $G=+0.052$, and the other class B conditions are below the reference as well; on MCC the strongest label-free attack ($\mathit{B\text{-}II\text{-}contrastive\text{-}embed}$, 0.068) ties with the reference (0.067), with $G=-0.001$ and no observed reduction. By the preset criterion, user C's AUC supports the claim that de-labeling makes the strongest label-free attack weaker than the true-label reference, while on MCC a stable gap has not formed. The conclusion is therefore preliminary evidence for this user, this base model, and this attack boundary, not a claim about all vendors and all business scenarios.

\section{Conclusion}

This paper studies a practical risk. When an enterprise hands official-document revision to an AI assistant and the vendor also records which option was finally chosen, the vendor can, as if marking exercises with an answer key, gradually learn selection rules that the enterprise has never made public. We call this unauthorized capability-copying process private operational policy stealing. The defense sends the vendor only the current request and lets the external AI return four candidates and their outcomes, while the final choice, the reasons for it, and the private rules stay local. Every call uses an independent anonymous API with no stable user identifier and no account, API key, billing, or session metadata, and three-company routing keeps a single vendor from seeing the complete history. $C_{\mathrm{O}}$ treats the logs as independent samples and spends no extra compute on cross-record linking, which is an attack boundary and a cost assumption rather than a denial of latent text similarity. What is at stake is not only who the user is, but how the user organizes long-horizon work, how the user judges quality, how a distinctive style forms, and the economic and competitive value that experience carries.

The paper then asks whether hiding the answers and cutting cross-record linking is really enough. When later requests carry forward the document state caused by earlier choices, does removing explicit history, even with request minimization or text abstraction on top, still prevent policy learning? Rather than test a single attack, we simulated the vendor asking directly, continuing to learn from independent request texts, voting with single-request visible rules, and self-training on model pseudo-labels, for eight label-free conditions inside the default boundary. The performance $U$ trained on true labels serves as the undefended reference, the performance $D$ of the strongest label-free attack after the defense serves as the residual risk, and $G=U-D$ gives the point-estimate difference from a single run. Methods that need user grouping or cross-record text linking stay out of the main determination, as does class C, which additionally uses other users' labels. Class C describes a realistic risk: when most users have not adopted the defense, the vendor can learn a general policy from their true choices and transfer it to the defended target under an extra linking assumption.

The formal results cover target user C and 320 independent confirmatory test requests. The default main experiment contains 7 training tasks (8 training stages) and 10 scorings; with the out-of-bounds class C stress test, the full reporting matrix contains 8 training tasks (10 training stages) and 11 scorings. Even where the results support the defense on AUC, they apply to this target user, this base model, this official-document task, and this attack boundary without cross-record linking. Future work has to add users, tasks, and models, and test stronger attackers that invest extra linking resources.

\end{document}